\documentclass[a4paper,11pt]{article}
\pdfoutput=1

\usepackage{jheppub}

\usepackage[T1]{fontenc}
\usepackage{graphicx}%
\usepackage{multirow}%
\usepackage{amsmath,amssymb,amsfonts}%
\usepackage{amsthm}%
\usepackage{mathrsfs}%
\usepackage[title]{appendix}%
\usepackage{xcolor}%
\usepackage{textcomp}%
\usepackage{manyfoot}%
\usepackage{booktabs}%
\usepackage{placeins}%
\usepackage{xspace}%

\newcommand{\pythia}{\textsc{Pythia}\xspace}
\newcommand{\herwig}{\textsc{Herwig}\xspace}

\newcommand{\lhc}{LHC\xspace}

\newcommand{\pt}{\ifmmode p_\mathrm{T}\else$p_\mathrm{T}$\expandafter\xspace\fi}
\let\oldeta\eta
\renewcommand{\eta}{\ifmmode\oldeta\else$\oldeta$\expandafter\xspace\fi}
\let\oldphi\phi
\renewcommand{\phi}{\ifmmode\oldphi\else$\oldphi$\expandafter\xspace\fi}

\newcommand{\vect}[1]{\boldsymbol{#1}}

\title{Bridging the generator gap: weight-space repair of neural networks for jet tagging with Fisher steering}

\author[a,b,1]{Aritra Bal,\note{Corresponding author.}}
\author[c]{Markus Klute}
\author[a,b]{and Michael Spannowsky}

\affiliation[a]{Institute for Theoretical Physics (ITP), Karlsruhe Institute of Technology (KIT),\\Wolfgang-Gaede-Stra\ss e 1, 76131 Karlsruhe, Germany}
\affiliation[b]{Institute for Quantum Materials and Technologies (IQMT), Karlsruhe Institute of Technology (KIT),\\Hermann-von-Helmholtz-Platz 1, D-76344 Eggenstein-Leopoldshafen, Germany}
\affiliation[c]{Institute of Experimental Particle Physics (ETP), Karlsruhe Institute of Technology (KIT),\\Wolfgang Gaede Stra\ss e 1, 76131 Karlsruhe, Germany}

\emailAdd{aritra.bal@kit.edu}
\emailAdd{markus.klute@kit.edu}
\emailAdd{michael.spannowsky@kit.edu}

\abstract{At the Large Hadron Collider, the separation of quark-enriched signals, such as those produced by vector boson fusion, from gluon-rich QCD backgrounds is important for many analyses. Machine learning taggers for this task are typically trained on simulated samples from Monte-Carlo event generators, which often differ in how they model quark and gluon jets. A neural network trained on one generator can lose discrimination power on another, reducing the gluon rejection at a given quark efficiency and contributing to the systematic uncertainty of analyses that use the tagger. We introduce \emph{weight-space repair}, a technique in which we use the Fisher information matrix of the network in parameter space, to locate the layers most sensitive to a change of generator (Fisher scouting) and identify the directions along which to adjust their weights (Fisher steering). The correction is a linear combination of these directions, with coefficients fitted on labelled target jets. We test the method on a convolutional neural network and the \texttt{ParticleNet} architecture. For \texttt{ParticleNet}, we show that five directions recover most of the gain in discrimination obtained by finetuning tens of thousands of weights on the same jets, for transfers in either direction between \herwig and \pythia. The convolutional network also approaches its finetuning benchmark with a larger set of steering directions. The method can in principle adapt differentiable classifiers to new input distributions well beyond particle physics.}


\begin{document}

\maketitle
\flushbottom

\section{Introduction}\label{sec:introduction}

Jets, the collimated sprays of hadrons initiated by quarks and gluons, are abundant in the final states recorded by the \lhc experiments ATLAS and CMS, and identifying the particle from which a jet originates gives direct access to the underlying hard process~\cite{Marzani:2019hun}. Among the many forms of jet tagging, the discrimination of light-quark-initiated from gluon-initiated jets is of particular interest, as many signatures of Standard Model processes and of physics beyond it, such as vector boson fusion or cascade decays of new heavy states, are enriched in quark jets, whereas QCD backgrounds are typically richer in gluon jets~\cite{FerreiradeLima:2016gcz}. In the past, the discrimination power of hand-crafted jet observables built from the kinematics of the constituents has been studied in detail~\cite{Gallicchio:2011xq,Gallicchio:2012ez,Larkoski:2014pca,Andersen:2016qtm,Gras:2017jty}. The advent of deep learning algorithms with hundreds of thousands to millions of parameters has now led to the best separation being obtained from such models. Techniques from computer vision~\cite{Cogan:2014oua}, in which jets have been treated as images and classified with convolutional networks~\cite{deOliveira:2015xxd,Komiske:2016rsd}, or as sets or point clouds of particles~\cite{Qu:2019gqs,Qu:2022mxj} have been successfully tested and applied to these high-energy physics problems.

For the case of quark-gluon discrimination where labels are not available in data, the corresponding taggers are trained on simulated jets with known labels. This requires a choice of event generator, and because these differ in their physics models, an algorithm trained this way may inherit a bias towards a particular generator. For example, the two event generators \herwig and \pythia have been observed to produce similar-looking quark jets but disagree on gluon jets. Quark and gluon jets are more alike in \herwig than in \pythia, whereas true measured distributions often tend to fall between the two~\cite{ATLAS:2014vax}. A tagger trained with one generator therefore performs differently on jets from another. This was reported in ref.~\cite{ATLAS:2017dfg} for convolutional neural networks (CNNs) acting on jet images, where a network trained on \herwig performed noticeably worse on \pythia jets than a network trained on \pythia. The same was reported in ref.~\cite{Butter:2022xyj} for the \texttt{ParticleNet} architecture. The gap in the other direction was smaller for the CNN, with a \pythia-trained tagger broadly retaining its performance on \herwig samples. 

Generator differences are usually treated as a systematic uncertainty; in that case, general methods such as adversarial training~\cite{Louppe:2016ylz,Englert:2018cfo} or domain adaptation~\cite{Ganin:2014fmy} may make the tagger insensitive to them. Approaches to decorrelate a quark/gluon tagger from the generator often end up affecting its performance, mainly because one of the leading observables for jet discrimination, namely the constituent multiplicity ($n_\mathrm{PF}$) is also responsible for much of the difference between \herwig and \pythia. A continuous interpolation between two samples, implemented by reweighting~\cite{Butter:2022xyj}, has been tried as a solution. Alternatively, training on mixed samples taken from data, with different signal fractions, can avoid labels taken from a generator altogether~\cite{Metodiev:2017vrx}. A pretrained network can also be finetuned on the target domain, though these techniques have mostly been applied for more complex problems such as jet foundation models or for transfer from fast to full detector simulation~\cite{Tani:2025osu,Schott:2026czu}. 

Once we know which regions of the parameter space within a neural network are responsible for a given behaviour such as generator dependence, our goal then becomes to examine if it is possible to \emph{fix} such behaviour, when undesirable, with minimal intervention. The method we propose relies on existing work which shows that neural networks can be trained and finetuned in subspaces much smaller than the entire parameter space~\cite{Li:2018intrinsic,Aghajanyan:2020intrinsic}. In general, the gradient is well-aligned with a few leading eigendirections of the Hessian~\cite{GurAri:2018tiny}. However, updates confined to this subspace are not guaranteed to reduce the loss~\cite{Song:2024tiny}. Our method uses the Fisher information matrix, which defines the natural metric on a model's parameter space~\cite{Amari:1998natural}. Recent work has applied such information-theoretic methods to jet classifiers~\cite{Bal:2026pzw, Kuntz:2026kuv}. Our contribution is to show that this quantity can help us identify the layers where this generator-dependent performance is concentrated, and then identify directions in weight space. We then show it is possible to use this small subset of direction vectors to \emph{steer} these weights and recover the loss in performance on a second generator's samples, while retaining performance on those from the original generator.

We regard this as an instance of a broader and, we believe, powerful idea, which we refer to as \emph{weight-space repair}. Instead of regenerating training samples, changing the training objective or retraining the network, we correct a trained tagger that has learned an undesirable behaviour directly in its weight space, with a targeted modification in only a few layers, along a few directions. The repaired tagger retains its architecture, with the correction being a single vector in weight space, specified by a few coefficients. This can be stored alongside the nominal weights and applied or removed as needed. Since only these few coefficients are fitted to labelled target jets, the repair is sample efficient and, as we show, preserves the performance on the source generator comparable to finetuning. Our approach differs from existing work in how it chooses where to intervene. The Fisher information matrix is used both to locate the layers in which the generator dependence resides and to calculate the directions along which the weights are to be moved. As it measures how strongly a change of the weights affects the predictions on target jets, its leading eigendirections are the directions in which a small weight change has the largest effect on the target predictions. These directions can be computed without labels. To the best of our knowledge, Fisher geometry has not previously been used in this dual role, first to localise and then to repair the behaviour of a trained network. We expect this to be valuable well beyond quark-gluon tagging, wherever a trained and validated network has to be adapted to a domain that differs from the one it was trained on, for instance between event generators, between detector simulations, or from simulation to data. Fisher steering is a form of domain adaptation in weight space. We demonstrate it for a tagger trained on one generator and adapted to another. The same procedure applies to other differences between training and application samples.

Using a CNN for jet tagging, it has been previously observed (Figure 11 of ref. \cite{ATLAS:2017dfg} and Figure 8 of ref. \cite{Komiske:2016rsd}) that:
\begin{equation}
    \label{eq:auc_order} 
    A_{P\to H} \simeq A_{H\to H} < A_{H\to P} < A_{P\to P}. 
\end{equation}
Here, $A_{X\to Y}$ is the Area Under the Curve (AUC) score of the tagger trained on samples from Generator $X$, applied to samples from Generator $Y$. $H$ and $P$ refer to the generators \herwig and \pythia respectively. We try to answer the two questions posed earlier: is it possible to easily identify the layers of a neural network responsible for a given behaviour, and if such behaviour is undesirable, can it be fixed minimally? To this end, we first introduce a layer-scouting strategy using the Fisher matrix evaluated on the target domain, alongside the gradient of the labelled loss to predict how much the loss would drop if only that layer were trained. The layers with the largest change are the ones driving the difference in performance on the target generator. This method is fully numerical and can be calculated using the base tagger without requiring any optimisation. A layer-wise scan, by contrast, finetunes the network once for each layer at a time, freezing all others. For \texttt{ParticleNet} (described in section~\ref{sec:cnn}) on a single A100 GPU, our \emph{Fisher scouting} procedure takes around 7 minutes per run, compared to approximately 110 minutes for a layer-wise scan, a speedup of more than 15x.

Now consider the performance gap of eq.~\eqref{eq:auc_order} when applying a \herwig tagger to \pythia samples. We can evaluate the Fisher matrix in this tagger's parameter space on a small unlabelled \pythia sample and restrict it to the layer subspace most sensitive to the performance gap, assuming we can identify it efficiently. Having done so, the leading eigenvectors of this restricted submatrix tell us which directions in the weight space affect the final output logit most strongly. Along these directions, we show we can learn a minimal linear adjustment of the weights (in these aforementioned layers) using a small labelled \pythia sample. Two additional coefficients are used to model an affine transform of the output logit. They absorb any recalibration so that the directional steering procedure lowers the loss mainly by reordering the jets. 

The directional adjustments then change the loss primarily by reordering the jets, and performance metrics such as AUC are comparable to full finetuning, or to finetuning the same layers on the same jets. This method, which we refer to as weight-space \emph{Fisher steering}, requires only up to a few dozen fitted parameters, and is shown to perform remarkably well with as few as 15 parameters (where we observe an AUC recovery of approximately 20\% using less than 1\% of the training sample for steering, compared to a recovery of about 25\% for a full finetune). Such a full or layer-wise finetune requires the retraining of thousands to hundreds of thousands of parameters. We then apply the procedure to the widely used \texttt{ParticleNet} tagger. For this architecture, the gap in generator-specific performance is present in both directions: $A_{P\to H} < A_{H\to H}$ and $A_{H\to P} < A_{P\to P}$, whereas only the second inequality holds true for the CNN. We therefore demonstrate that our procedure is not unidirectional and dependent on a single generator, but is effective across the gap $H\rightleftharpoons P$.

The remainder of this paper is organised as follows. In section~\ref{sec:cnn} we describe the \pythia and \herwig jet samples and the two taggers, a CNN acting on jet images and \texttt{ParticleNet}, and show the generator gap for both. Section~\ref{sec:methods} introduces our methodology: the Fisher scouting procedure for identifying the active layers in section~\ref{sec:scouting}, the weight-space Fisher steering along the leading Fisher directions of these layers in section~\ref{sec:steering}, and the experimental setup, including the sample sizes, the baselines and the recovery metric, in section~\ref{sec:setup}. We present our results in section~\ref{sec:results}. We first compare the layers selected by Fisher scouting with those found by a layer-by-layer finetuning in section~\ref{sec:active_layers}, and then study in section~\ref{sec:recovery} the recovered performance on the target generator as a function of the number of steering directions and of labelled target jets, together with the performance retained on the source generator. Throughout, we compare Fisher steering with finetuning of the active layers and the full network, as well as steering along random directions, which either yields no significant improvement or recovers less of the gap while requiring more directions and longer optimisation. We summarise our findings and give an outlook in section~\ref{sec:conclusion}.

\section{Deep learning on jets: back to the basics}\label{sec:cnn}

We use the publicly available quark and gluon jet samples of ref.~\cite{Komiske:2018cqr}, generated with \pythia~8.226~\cite{Sjostrand:2014zea} and \herwig~7.1.4~\cite{Bellm:2017bvx} respectively, and without an accompanying detector simulation. Jets are clustered with the anti-$k_\mathrm{T}$ algorithm with $R=0.4$ and required to have $\pt\in[500,550]$~GeV and $|y|<1.7$. For each generator, we have $2\times10^{6}$ jets divided equally between the two classes, which we then split into $1.4\times10^{6}$ training, $3\times10^{5}$ validation and $3\times10^{5}$ test jets. 

\begin{figure*}[t]
    \centering
    \includegraphics[width=0.49\textwidth]{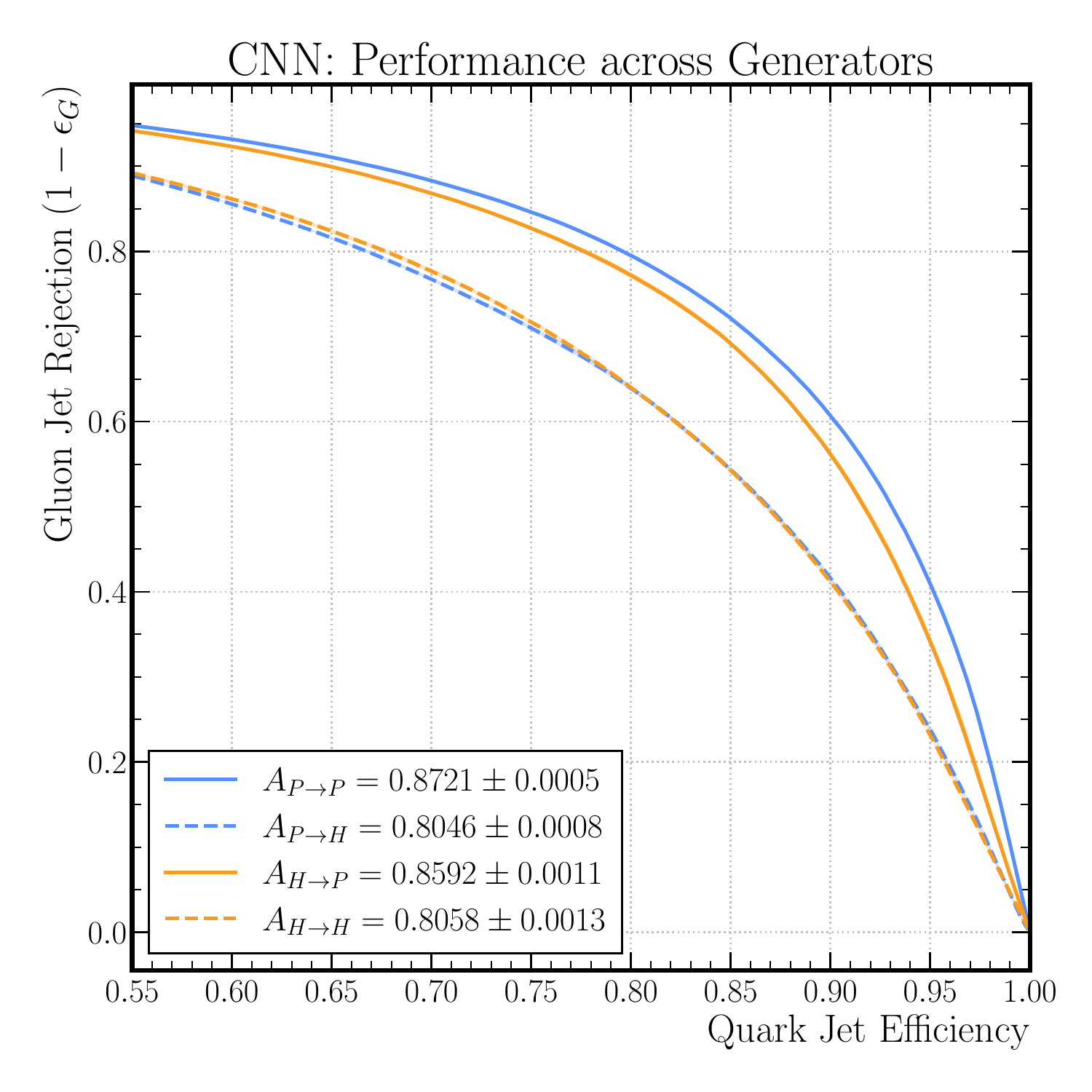}\hfill
    \includegraphics[width=0.49\textwidth]{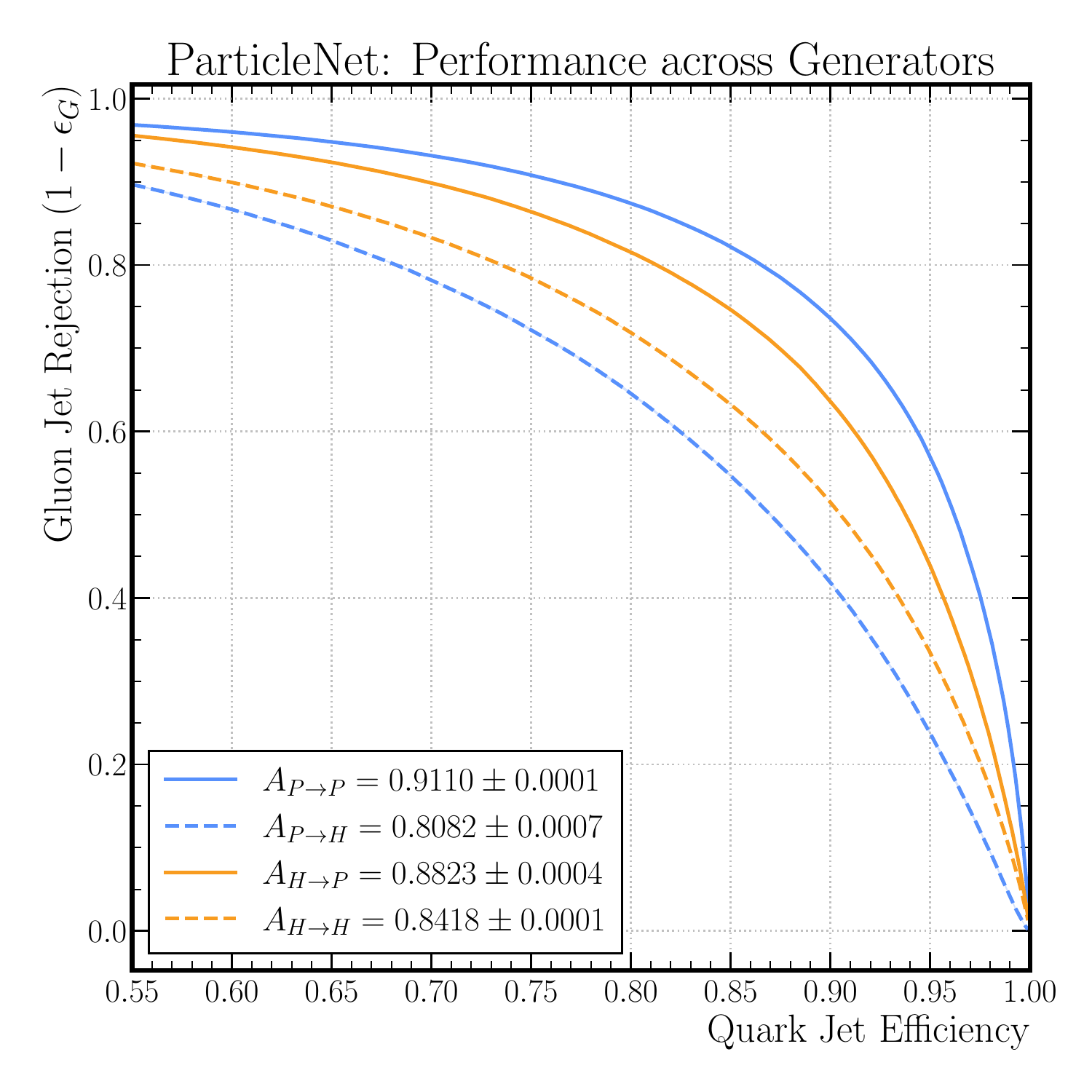}
    \caption{Gluon jet rejection $1-\epsilon_G$ against quark jet efficiency for the CNN (left) and \texttt{ParticleNet} (right), trained on \pythia (blue) and on \herwig (orange), and evaluated on $3\times10^{5}$ \pythia (solid) and \herwig (dashed) test jets. Each network is trained 5 times using independent random seeds.}
    \label{fig:network_roc}
\end{figure*}

For quark-gluon discrimination, we first reuse the CNN architecture of ref.~\cite{Komiske:2016rsd}: three convolutional layers with a total of $152{,}130$ parameters. For the rest of this paper, we refer to these convolutional layers as \textsc{Conv1}, \textsc{Conv2} and \textsc{conv3}, respectively. The difference between the two output units is what we call the network logit. We train five networks with different seeds on each generator dataset, following a training configuration identical to the original reference. We see that the network performances follow the ordering of eq.~\eqref{eq:auc_order} as shown in the left panel of figure~\ref{fig:network_roc}.

While CNNs are powerful for jet discrimination, architectures that exploit the point-cloud nature of jet-constituent momenta have long superseded them. One such example is \texttt{ParticleNet}~\cite{Qu:2019gqs}, which treats a jet as an unordered set of particles and processes it with a sequence of \textsc{EdgeConv}~\cite{Wang:2019} blocks. Each block updates the features of a particle from those of its $K$ nearest neighbours, which are recomputed in the learned feature space after every block. The final particle features are averaged over the jet and passed to fully connected layers. Our implementation has $152{,}668$ trainable parameters with reductions to the \textsc{EdgeConv3} and dense layers, making it comparable in count to the CNN. We follow the training setup of the original reference and train five networks with different seeds on each generator of the dataset described above. Unlike the CNN, \texttt{ParticleNet} shows a generator gap on both test sets: the \pythia-trained network is also noticeably worse than the \herwig-trained one on \herwig jets (right panel of figure~\ref{fig:network_roc}). This gap in both directions, previously reported in Figure 1 of ref.~\cite{Butter:2022xyj} makes \texttt{ParticleNet} a good benchmark for our method, since it allows the adaptation to be tested across both sides of the generator gap.

\section{Methodology}\label{sec:methods}

\subsection{Identifying the right layers: Fisher scouting}\label{sec:scouting}

Consider a neural network for jet tagging with parameters $\vect{\theta}_S$, trained on jets from a source generator and observed to perform worse on target generator jets. For any neural network, parameters can be grouped layer-wise in blocks $\vect{\theta}_l$. Not all blocks need to be equally sensitive to the gap. We therefore want to find the block whose retraining on target jets, with all other blocks frozen, would lower the target loss the most. The simplest way would be to finetune each layer in turn while freezing all others, as done for the layer selection in surgical finetuning~\cite{Lee:2022surgical}. In this section, we introduce a method which we name \emph{Fisher scouting} which finds these layers, using a quadratic expansion of the target loss around the trained weights. Such second-order expansions have in the past been used to predict the change in loss caused by a change of the weights, for example to prune networks~\cite{Hassibi:1992obs}.

A tagger trained on one generator is usually miscalibrated on the other. Recalibrating the output lowers the loss while leaving the ordering of the jets, and therefore the AUC, unchanged, and every layer could contribute to such a recalibration. We therefore first fit an affine map of the output logit, $z \to \alpha z + \beta$, on a set of labelled target jets. We represent the output logit as $z(x) = (\vect{w}_1 - \vect{w}_0)^{\mathsf{T}} \vect{h}(x) + b_1 - b_0$, where $\vect{h}$ are the activations entering the output layer and $\vect{w}_i$, $b_i$ the weights and bias of output unit $i$. The shift direction $\vect{u}_1$ and the scale direction $\vect{u}_2$ are unit vectors in weight space that are zero outside the output layer, and are responsible for only an affine transform of the output:
\begin{equation}
    \label{eq:shift_scale}
    \vect{u}_1 = \frac{\vect{e}_{b_1} - \vect{e}_{b_0}}{\sqrt{2}}, \qquad \vect{u}_2 = \frac{\vect{s} - (\vect{s}^{\mathsf{T}}\vect{u}_1)\,\vect{u}_1}{\left\|\vect{s} - (\vect{s}^{\mathsf{T}}\vect{u}_1)\,\vect{u}_1\right\|}.
\end{equation}
Here, $\vect{e}_{b_i}$ is the unit vector of bias $b_i$ and $\vect{s}$ contains the current output-layer weights and biases, being zero elsewhere. A step along $\vect{u}_1$ adds a constant to $z$, and a step along $\vect{s}$ multiplies $z$ by a constant, so any combination $c_1 \vect{u}_1 + c_2 \vect{u}_2$ maps the logit exactly to $\alpha z + \beta$. For $\alpha > 0$ this leaves the ordering of the jets, and therefore the AUC, unchanged. Fitting $c_1$ and $c_2$ modifies $\vect{\theta}_S$ in the output layer only, and we call the resultant calibrated weights $\vect{\theta}_c = \vect{\theta}_S + c_1 \vect{u}_1 + c_2 \vect{u}_2$. They differ from $\vect{\theta}_S$ only in the 258 parameters of the output layer, for both the CNN and \texttt{ParticleNet}. Thereafter on a separate set of $n_f$ unlabelled target jets we evaluate the Fisher information matrix~\cite{Amari:1998natural}:
\begin{equation}
    \label{eq:fisher}
    F = \frac{1}{n_f}\sum_{i=1}^{n_f} \omega_i\, \nabla_{\vect{\theta}} z_i\, (\nabla_{\vect{\theta}} z_i)^{\mathsf{T}}, \qquad \omega_i = p_i(1-p_i),
\end{equation}
where $z_i$ is the logit of jet $i$, $p_i = \sigma(z_i)$ its predicted quark probability, and $\omega_i = p_i(1-p_i) = \mathrm{d}p_i/\mathrm{d}z_i$ the variance of the predicted label. The weight is largest for jets the tagger finds ambiguous and vanishes for confidently classified ones. Since $\omega_i$ uses the predicted probabilities rather than the labels, this is the Fisher matrix of the model itself, which equals the generalised Gauss-Newton matrix of the cross-entropy loss, and not the empirical Fisher~\cite{Martens:2014natural,Kunstner:2019fisher}. The Fisher information has also been used to rank the importance of individual parameters for a task~\cite{Kirkpatrick:2016ewc,Sung:2021fish}. This quantity measures how strongly a small change of the weights moves the predicted probabilities on target jets. The evaluation of $F$ itself does not require labels, which enter later through the gradient $\vect{g}$ of the binary cross-entropy on the (labelled) jets.

If we now perturb the weights of block $l$ by a small $\vect{\delta}_l$, the target loss is approximated by:
\begin{equation}
    \label{eq:quadratic}
    L(\vect{\theta}_c + \vect{\delta}_l) \approx L(\vect{\theta}_c) + \vect{g}_l^{\mathsf{T}}\vect{\delta}_l + \tfrac{1}{2}\,\vect{\delta}_l^{\mathsf{T}}\left(F_{ll} + \mu\mathbf{I}\right)\vect{\delta}_l,
\end{equation}
where $F_{ll}$ is the diagonal block of $F$ belonging to layer $l$, and $\mu$ is a necessary damping term, as in the Levenberg-Marquardt method~\cite{Levenberg:1944,Marquardt:1963}.\footnote{With only $n_f$ jets, $F$ is insensitive to most directions in a large layer and predicts no change in the output along them. The undamped step would move arbitrarily far in those directions, if not for the damping $\mu$ to keep the step small, in the regions where the quadratic approximation breaks down.} The minimum can be found by one iteration of the Newton method, and is lower than $L(\vect{\theta}_c)$ by $\tfrac{1}{2}\, \vect{g}_l^{\mathsf{T}}(F_{ll}+\mu\mathbf{I})^{-1} \vect{g}_l$. With few labelled jets this quantity is biased upwards, as the statistical noise of $\vect{g}_l$ adds a positive term that grows with the size of the layer. We remove this bias by splitting the labelled jets into two halves $A$ and $B$, whose gradient noise is independent, and then define the predicted gain of layer $l$ as:
\begin{equation}
    \label{eq:delta_l}
    \Delta L_l = \tfrac{1}{2}\, \vect{g}_l^{A\,\mathsf{T}} \left(F_{ll} + \mu\mathbf{I}\right)^{-1} \vect{g}_l^{B}, \qquad f_l = \frac{\Delta L_l}{\Delta L_\mathrm{all}}.
\end{equation}
Here, $\Delta L_\mathrm{all}$ is the first expression but evaluated for all parameters at once. The damping $\mu = \kappa~\mathrm{Tr}(F)/\min(n_f, P)$, with $P$ the number of parameters, is computed once from the Fisher matrix of all parameters and used for every layer, so that the gains $\Delta L_l$ of different layers are compared at the same damping. Since $F$ is a sum of $n_f$ rank-one terms, its rank is at most $\min(n_f, P)$. When it attains this maximal rank, $\mathrm{Tr}(F)/\min(n_f, P)$ is the mean of its non-zero eigenvalues, with $\mu$ being the fraction $\kappa$ of this quantity. We choose the value $\kappa = 0.01$, having tried both $0.1$ and $1$. The larger values of $\kappa$ are unsuitable since they move $\Delta L_l$ towards a comparison of raw gradient sizes, similar to gradient-norm criteria for choosing layers, which favours layers close to the output. The values of $f_l$ estimated with this procedure can finally be used to rank the sensitivity of each layer of a general architecture to the performance gap.

Forming $F_{ll}$ in its entirety is expensive, because the convolutional and \textsc{EdgeConv} layers of our taggers hold anywhere between $10^4$ and $7\times10^4$ parameters each. Writing $F_{ll} = \tilde{J}_l^{\mathsf{T}}\tilde{J}_l$, where the rows of $\tilde{J}_l$ are the weighted per-jet gradients $\sqrt{\omega_i/n_f}\,\nabla_{\vect{\theta}_l} z_i$, the Woodbury identity~\cite{Hager:1989woodbury} turns eq.~\eqref{eq:delta_l} into:
\begin{equation}
    \label{eq:woodbury}
    \begin{split}
    \Delta L_l = \frac{1}{2\mu}\Big[\,&\vect{g}_l^{A\,\mathsf{T}} \vect{g}_l^{B} \\
    &- \big(\tilde{J}_l \vect{g}_l^{A}\big)^{\mathsf{T}} \left(K_l + \mu\mathbf{I}\right)^{-1} \tilde{J}_l \vect{g}_l^{B}\Big],
    \end{split}
\end{equation}
with $K_l = \tilde{J}_l\tilde{J}_l^{\mathsf{T}}$. This form needs only the $n_f\times n_f$ kernel $K_l$, as in subsampled natural-gradient methods~\cite{Ren:2019subsampled}, and a Cholesky solve. For $\Delta L_\mathrm{all}$ the kernels and the products $\tilde{J}_l \vect{g}_l$ are summed over layers, so the full Jacobian is never stored. The whole procedure can therefore be performed with one pass of per-jet gradients over the unlabelled jets, two labelled gradients and one small linear solve per layer, in addition to the two-parameter calibration fit. As will be shown in the results later, the layer-ranking obtained via the Fisher scouting procedure is highly correlated with that obtained by the much more expensive layer-by-layer finetune.

\subsection{Weight-space Fisher steering}\label{sec:steering}

Within the active layers, we now look for the directions in weight space along which a change moves the predictions on target jets the most. The shift and scale directions $\vect{u}_1$ and $\vect{u}_2$ of eq.~\eqref{eq:shift_scale}, which only recalibrate the logit, are added to every fit.

Now, let $\Pi$ be the projector onto the parameters of the active layers. We evaluate the Fisher matrix of eq.~\eqref{eq:fisher} at the source weights $\vect{\theta}_S$ on the $n_f$ unlabelled target jets and compute the leading eigenvectors of this projected matrix,
\begin{equation}
    \label{eq:eigen}
    \Pi F \Pi\, \vect{v}_k = \lambda_k \vect{v}_k, \quad \lambda_1 \geq \lambda_2 \geq \dots, \quad \|\vect{v}_k\| = 1 .
\end{equation}
The mode function $\phi_k$ of a direction is the change of the logit per unit step along this unit eigenvector $\vect{v}_k$. Its eigenvalue therefore equals the mean square of $\phi_k$ over the target jets, weighted per jet by $\omega_i = p_i(1-p_i)$ as in eq.~\eqref{eq:fisher}:
\begin{equation}
    \label{eq:mode}
    \phi_k(x) = (\nabla_{\vect{\theta}} z(x))^{\mathsf{T}} \vect{v}_k, \qquad \lambda_k = \frac{1}{n_f}\sum_{i=1}^{n_f}\omega_i\, \phi_k(x_i)^2 .
\end{equation}
As before, forming $F$ itself is not necessary. The Lanczos method~\cite{Lanczos:1950} allows us to find the eigenvectors from products $F \vect{v} = \frac{1}{n_f}\sum_i \omega_i \nabla_{\vect{\theta}} z_i\, ((\nabla_{\vect{\theta}} z_i)^{\mathsf{T}} \vect{v})$. Each such product requires one forward-mode and one reverse-mode differentiation pass over the jets~\cite{Pearlmutter:1994hessian,Schraudolph:2002curvature}. For the purpose of this paper, we limit ourselves to the leading $K_\mathrm{max}=45$ directions. 

In addition to the exact affine recalibration directions, some directions change the logit mostly as a function of itself, $\phi_k(x) \approx \psi(z(x))$. Moving along such a direction can rescale the scores without reordering the jets, and therefore not improve the tagging performance in any sense. We therefore first sort the jets by $z$ into bins $b$ of equal population, such that the jets within a bin have nearly the same score. The mean $\langle \phi_k \rangle_b$ of $\phi_k$ in each bin is then the part of $\phi_k$ that can be predicted from $z$, and the quantity:
\begin{equation}
    \label{eq:eta}
    \eta_k = \frac{\mathrm{Var}_b\left(\langle \phi_k \rangle_b\right)}{\mathrm{Var}\left(\phi_k\right)}
\end{equation}
is the variance of the bin mean across bins divided by the overall variance. Intuitively, a value of $\eta_k$ close to 1 means that the variance within a bin is low. In this case, jets with similar scores are shifted in the same manner, which only recalibrates the output. On the other hand, a value close to 0 means that most of the variance comes from within the bins. This means that $\phi_k$ varies among jets with similar scores, and therefore a step in the corresponding directions shifts them by different amounts. This can change the ordering of jets and actually improve the separation. Therefore, we drop directions with $\eta_k > 0.5$ and rank the others by their eigenvalue, to arrive at our final list of sensitive directions.\footnote{We choose not to tune this value $0.5$; it separates directions that act mainly at fixed score from those that act mainly as a function of the score. As will be seen later, this step has negligible effect, though it still serves as a useful guard.} We note that no labels were required for the $\eta_k$ estimation. 

Having accounted for calibration-only effects, the weight space steering procedure is now applied to the source tagger, by moving the source weights along the first $K$ kept directions, and the two recalibration directions:
\begin{equation}
    \label{eq:steering}
    \vect{\theta}(\vect{a}, \vect{c}) = \vect{\theta}_S + \sum_{k=1}^{K} a_k \vect{v}_k + c_1 \vect{u}_1 + c_2 \vect{u}_2 .
\end{equation}
Here, $\vect{a} = (a_1,\dots,a_K)^{\mathsf{T}}$ and $\vect{c} = (c_1, c_2)^{\mathsf{T}}$ are the steering and recalibration coefficients. We fit these $K+2$ coefficients on the $N$ labelled target jets by minimising the usual binary cross-entropy loss term:
\begin{equation}
    \label{eq:bce}
    L(\vect{a}, \vect{c}) = -\frac{1}{N}\sum_{j=1}^{N}\Big[y_j \log p_j + (1-y_j)\log(1-p_j)\Big],
\end{equation}
where $p_j$ is the predicted quark probability and $y_j$ the label of jet $j$. The minimisation uses full-batch L-BFGS~\cite{Liu:1989lbfgs} starting from $\vect{a} = \vect{c} = \vect{0}$. After every step we evaluate the loss on $N/4$ labelled validation jets and keep the coefficients with the lowest validation loss. The fitting procedure is stopped when this loss has not improved for a fixed number of steps, which in machine learning parlance is commonly known as patience. Because $c_1$ and $c_2$ absorb any affine recalibration, the gains observed by steering using coefficients $a_k$ come from reordering the jets.

The update rule of eq.~\eqref{eq:steering} affects all weights of the active layers. However, these weights cannot move freely, but can only be steered within a $K$-dimensional subspace fixed in advance from a small sample of unlabelled jets comprising less than $1\%$ of the available sample. The labelled jets effectively determine just $K+2$ coefficients. A finetune of the same layers adjusts all of these parameters from the labelled jets in unrestricted fashion. Past work on restricting training and finetuning to low-dimensional subspaces has been shown to perform competitively as compared to unrestricted training~\cite{Li:2018intrinsic,Aghajanyan:2020intrinsic}. Therefore as a control, we repeat the fit using instead $K$ random orthonormal directions in the active layers.

\subsection{Setup}\label{sec:setup}

We have three measurable gaps available to us, to test the effectiveness of our two-stage procedure, these being $\Delta \mathrm{AUC}_{H\to P}^\mathrm{CNN}$, $\Delta \mathrm{AUC}_{H\to P}^\mathrm{ParticleNet}$ and $\Delta \mathrm{AUC}_{P\to H}^\mathrm{ParticleNet}$. Testing both directions for \texttt{ParticleNet} serves to show that the procedure is broadly agnostic to the choice of source and target generator. Each of the 5 trained networks per source is adapted independently using the methods described above. Their improvement in performance is gauged by comparing to the mean of the 5 networks trained on the target generator, as in eq.~\eqref{eq:recovery}. We now briefly describe the sample sizes used at each step of the procedure. 

The dataset and its splits were previously described in section~\ref{sec:cnn}. The Fisher Information matrix required in the scouting and the steering procedures uses a draw of $n_f = 10^4$ unlabelled jets from the training split of the target generator, this being kept same across seeds, representing less than $1\%$ of the total available dataset. The Fisher scouting computes the calibration and the gradients $\vect{g}^A$ and $\vect{g}^B$ of eq.~\eqref{eq:delta_l} on $10^5$ labelled jets drawn from the target validation split. To compare performance scaling with dataset size, we fit the steering coefficients on $N \in \{10^2, 10^3, 10^4, 10^5\}$ labelled target jets again drawn from the training split. Each subsequently larger sample contains the smaller ones. The fit procedure early stopping is conditioned on $N/4$ labelled target validation jets. The bins for $\eta_k$ are populated using $3\times 10^5$ jets drawn from the respective train splits. Finally, each steered or finetuned tagger is evaluated on the respective test sets of $3\times10^5$ jets per generator.

With the Fisher scouting procedure, we identify the 2 layers with the highest sensitivity to the generator gap, and subsequently use these as the active layers. We compute the leading $45$ Fisher directions, retaining those with $\eta_k \le 0.5$. This additional cut has no effect on the CNN for which all directions were retained, and minimal effect on \texttt{ParticleNet}, where at most two and in most cases zero directions had to be dropped. For steering the respective taggers along the $K$ directions, we progressively use $K \in \{1, 2, 5, 10, 15, 30, \mathrm{all}\}$. Then, the L-BFGS optimiser uses a strong Wolfe line search with a step size of $1$ for the CNN and $0.08$ for \texttt{ParticleNet}, the latter being necessary because its output responds very strongly along these directions. The random control studies for both architectures use identical settings.

Finally as baselines, we finetune the active layers, and separately the full network, on the same labelled and validation jets for at most $50$ epochs with a patience of $5$ epochs. The CNN is finetuned with Adam at a constant learning rate of $10^{-4}$, being a factor of ten lower than what was used for the original training. \texttt{ParticleNet} is finetuned with AdamW (weight decay $10^{-4}$) and the three-phase one-cycle schedule of its original training (linear warm-up over 40\% of the steps, then linear decay), with these learning rates being additionally scaled down by a factor of 30.

We report the AUC and the gluon rejection $1/\epsilon_G$ at a fixed quark efficiency as our metrics to gauge the performance improvement. For a given metric $m$, the recovered fraction is defined as:
\begin{equation}
    \label{eq:recovery}
    R_m = \frac{m - m_S}{\bar{m}_T - m_S}.
\end{equation}
This number, nominally less than 1, compares an adapted tagger on target test jets with its own source-trained network, $m_S$, and with the mean of the target-trained networks, $\bar{m}_T$. A value of $R_m = 0$ means no change, whereas $R_m = 1$ matches the performance of a network trained on the target generator. All mean and standard deviation numbers quoted here are over 5 seeds.

\section{Results}\label{sec:results}

\subsection{Active layer identification}\label{sec:active_layers}
Fisher scouting (section~\ref{sec:scouting}) ranks the jet tagger layers by their relative sensitivity to the gap between generators.  We use the scouting fraction $f_l$ of eq.~\eqref{eq:delta_l}, as a measure of the gain per layer. We note that these fractions need not sum up to unity, because the attainable gains overlap across layers. What matters to us therefore, is the ordering of the layer-wise gains, so that we know the layers whose parameters are to be steered. Table~\ref{tab:scouting} lists these fractions  for each layer for the possible generator gaps (one for the CNN, two for \texttt{ParticleNet}). We observe that the gains are concentrated in the convolutional blocks of the architecture, which rank higher than the batch normalisation, dense and output layers.

\begin{table}[t]
    \centering
    \setlength{\tabcolsep}{4pt}
    \begin{tabular}{lccc}
        \toprule
        & CNN & \multicolumn{2}{c}{\texttt{ParticleNet}} \\
        Layer & $H\to P$ & $H\to P$ & $P\to H$ \\
        \midrule
        Input BN & -- & $0.26 \pm 0.03$ & $0.15 \pm 0.02$ \\
        \textsc{(Edge)Conv1} & {\boldmath$0.28 \pm 0.03$} & {\boldmath$0.54 \pm 0.04$} & {\boldmath$0.53 \pm 0.04$} \\
        \textsc{(Edge)Conv2} & {\boldmath$0.15 \pm 0.02$} & {\boldmath$0.63 \pm 0.02$} & {\boldmath$0.62 \pm 0.02$} \\
        \textsc{(Edge)Conv3} & $0.15 \pm 0.03$ & $0.42 \pm 0.03$ & $0.42 \pm 0.01$ \\
        Dense & $0.08 \pm 0.03$ & $0.39 \pm 0.03$ & $0.37 \pm 0.02$ \\
        Output & $0.03 \pm 0.01$ & $0.30 \pm 0.03$ & $0.30 \pm 0.02$ \\
        \midrule
        Spearman $\rho$ & $0.92 \pm 0.13$ & $0.90 \pm 0.03$ & $0.93 \pm 0.03$ \\
        \bottomrule
    \end{tabular}
    \caption{Fisher scouting fractions $f_l$ at damping $\kappa = 0.01$ for both architectures. The last row states the Spearman rank correlation between $f_l$ and the recovered fraction $R_{\mathrm{AUC}}$ of the single-layer finetunes at $N = 10^5$, mean $\pm$ standard deviation over the five seeds.}
    \label{tab:scouting}
\end{table}

\begin{figure}[t]
    \centering
    \includegraphics[width=0.49\linewidth]{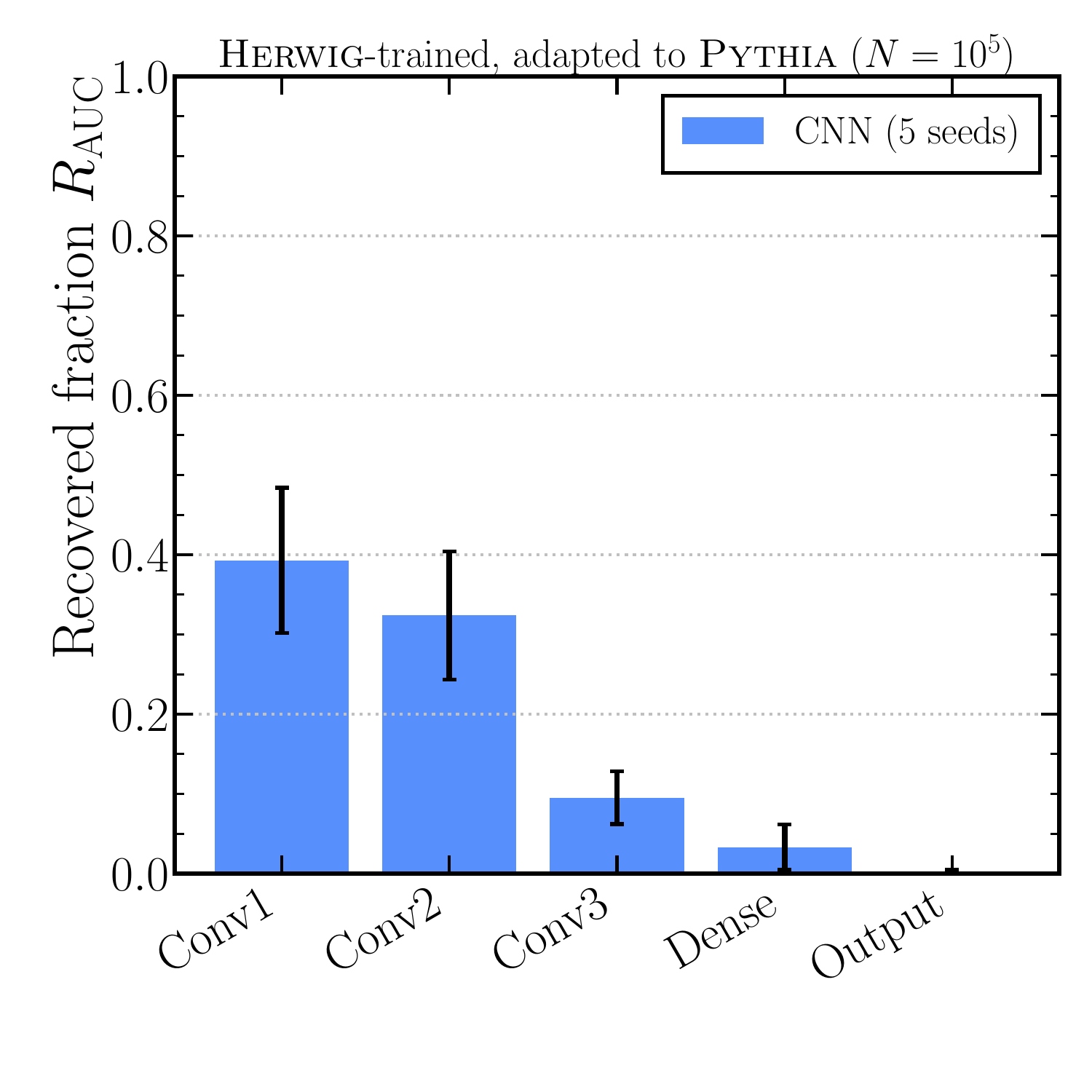}\hfill
    \includegraphics[width=0.49\linewidth]{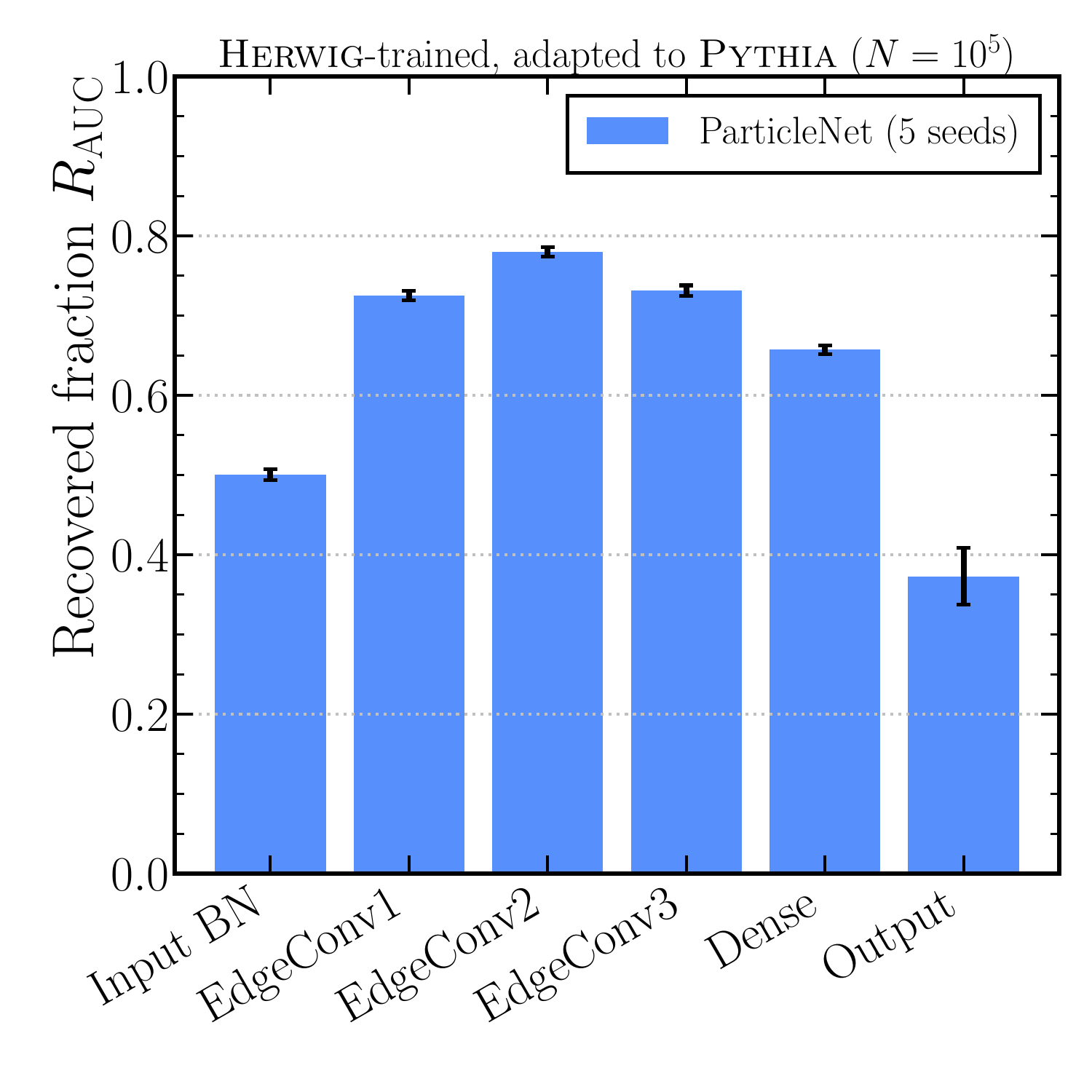}
    \caption{Recovered fraction $R_{\mathrm{AUC}}$ of single-layer finetunes for \herwig$\to$\pythia at $N = 10^5$, for the CNN (left) and \texttt{ParticleNet} (right).}
    \label{fig:layer_finetune}
\end{figure}

For the CNN, the numbers of table~\ref{tab:scouting} indicate \textsc{Conv1} to be the primary driver, with \textsc{Conv2} and \textsc{Conv3} agreeing within errors. For \texttt{ParticleNet}, the \textsc{EdgeConv2} layer plays the primary role. A comparison of the rank ordering can be made against a finetuning of the network layer-by-layer, as shown in figure~\ref{fig:layer_finetune} and in the high Spearman coefficient values of table~\ref{tab:scouting}. For both architectures, the highest contributing layer concurs with table~\ref{tab:scouting}, serving as a validation of what we were already able to infer with the Fisher scouting procedure. For the purpose of this paper, we limit ourselves to 2 active layers per architecture, choosing the layers identified by the scouting procedure. Given that the finetuning for \texttt{ParticleNet} spreads the gains across layers to an extent more than the CNN, we also use a finetune of the full network as the stronger reference to compare against, in addition to a finetune of the two active layers. These form the two finetuning strategies used in this paper, and are referred to as such in subsequent sections.  

\subsection{Performance recovery}\label{sec:recovery}
The metric to gauge recovery in performance across the gap was previously defined in eq.~\eqref{eq:recovery}. We use two metrics for the figures and tables in this section, these being the Area Under the ROC Curve (AUC) score, and the gluon rejection factor $1/\epsilon_G$ at a fixed quark efficiency $\epsilon_Q=0.7$. This gluon rejection factor should not be confused with the gluon jet rejection $1-\epsilon_G$ of figure~\ref{fig:network_roc}, as both terms are sometimes used to plot a ROC curve (the former with a log scale on the $\mathrm{Y}$ axis). 

\begin{figure*}[t]
    \centering
    \includegraphics[width=0.32\textwidth]{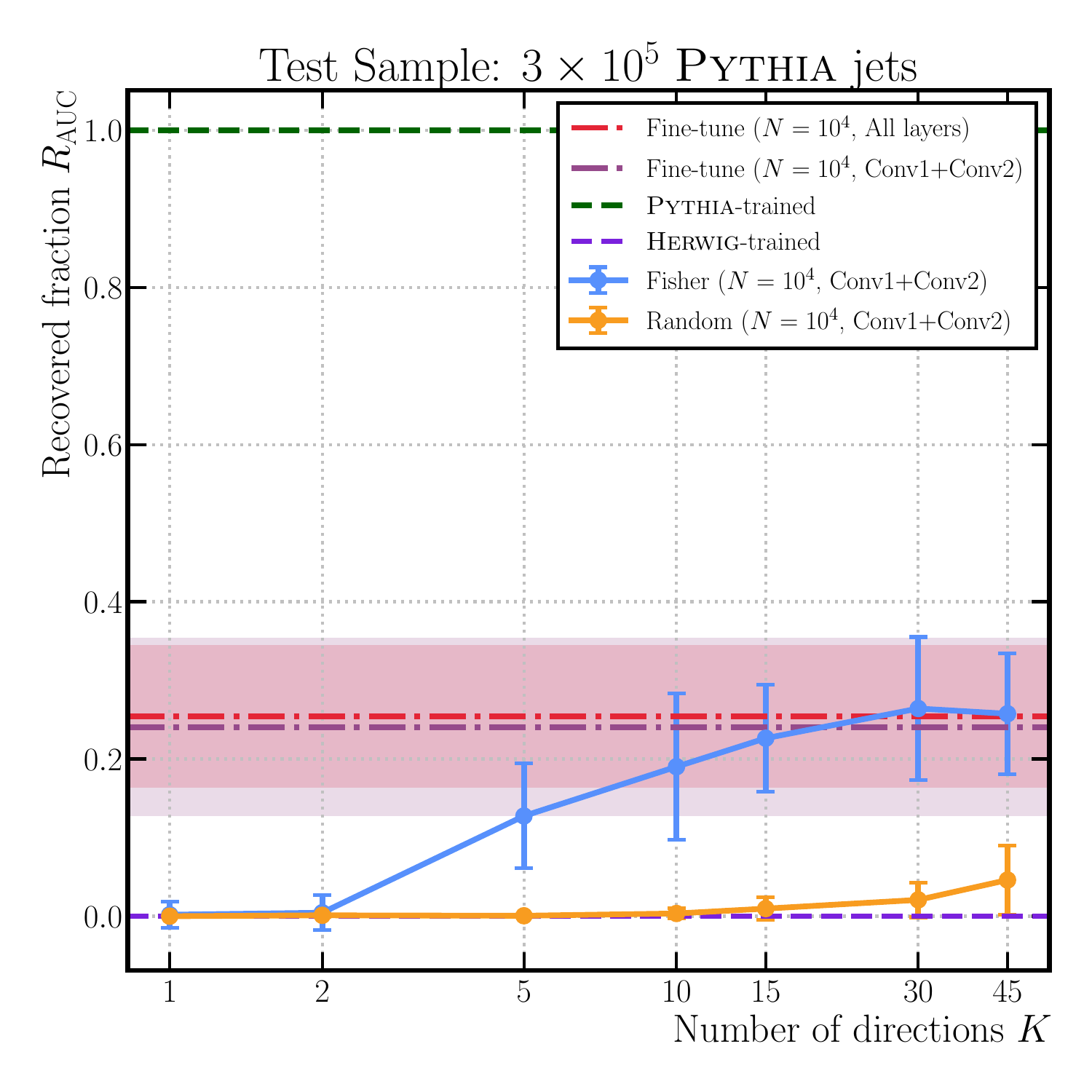}\hfill
    \includegraphics[width=0.32\textwidth]{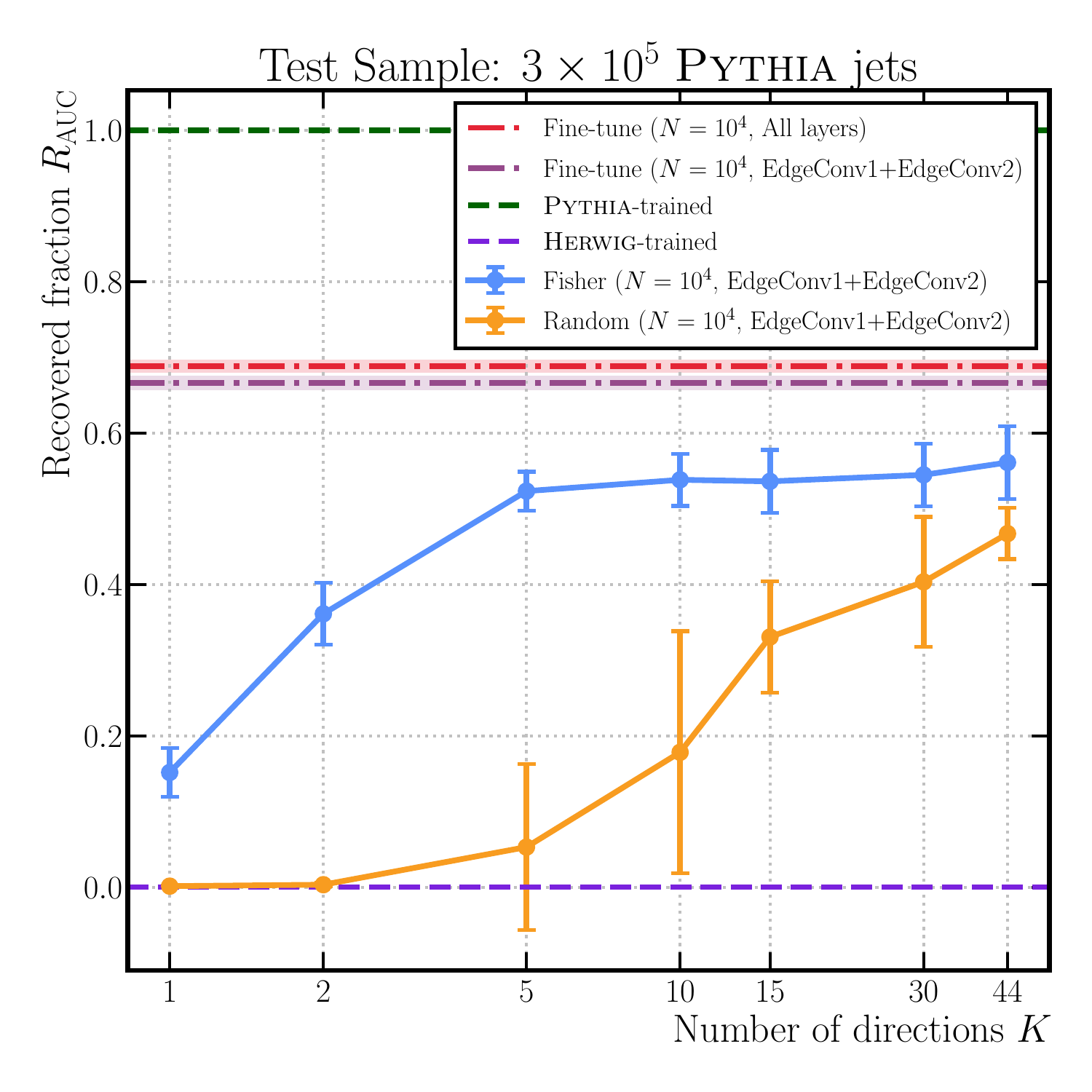}\hfill
    \includegraphics[width=0.32\textwidth]{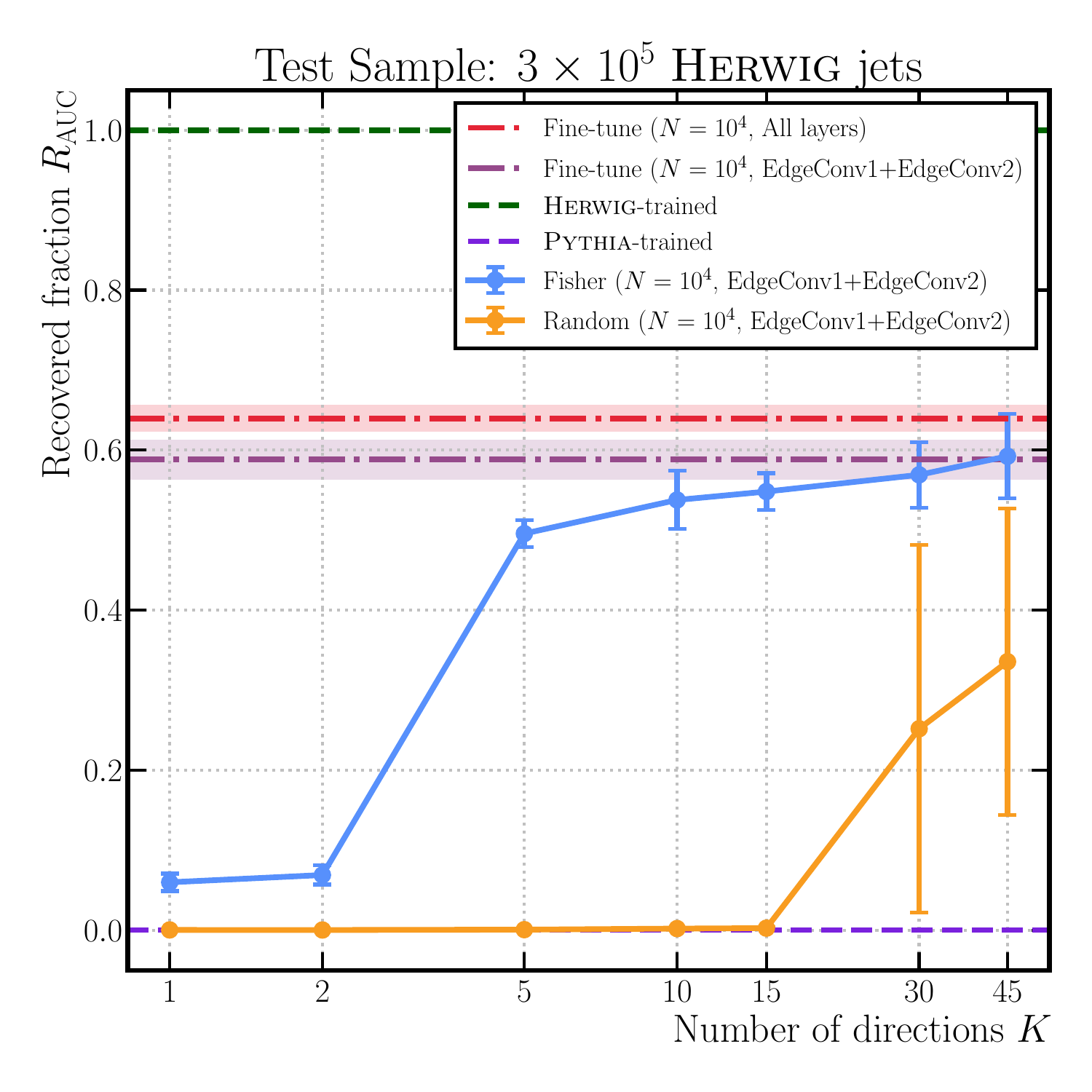}
    \caption{Recovered fraction $R_{\mathrm{AUC}}$ on the target test set against the number of directions $K$, for $N = 10^4$ labelled target jets. Left: CNN, \herwig$\to$\pythia; middle: \texttt{ParticleNet}, \herwig$\to$\pythia; right: \texttt{ParticleNet}, \pythia$\to$\herwig. }
    \label{fig:R_vs_K}
\end{figure*}

\begin{figure*}[t]
    \centering
    \includegraphics[width=0.32\textwidth]{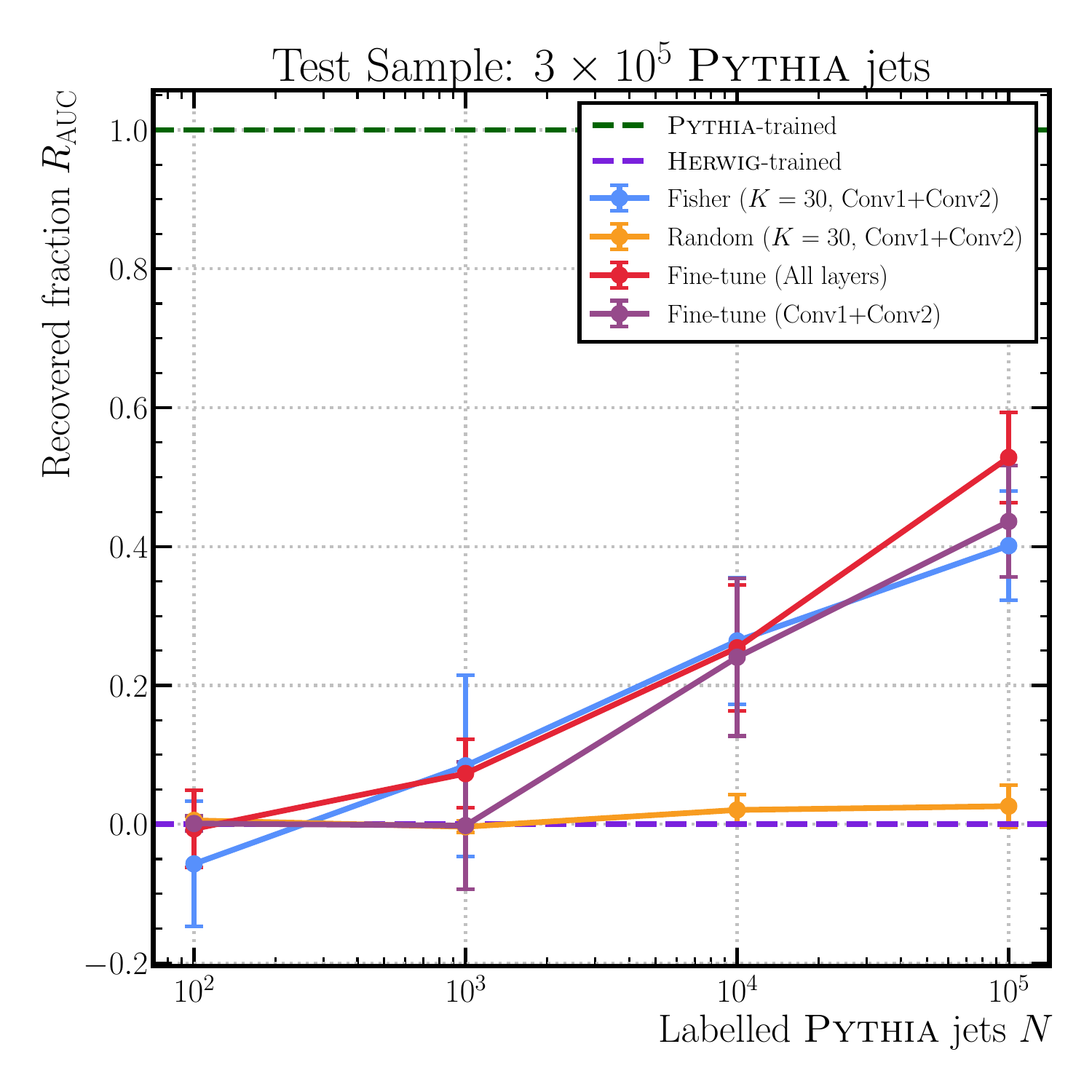}\hfill
    \includegraphics[width=0.32\textwidth]{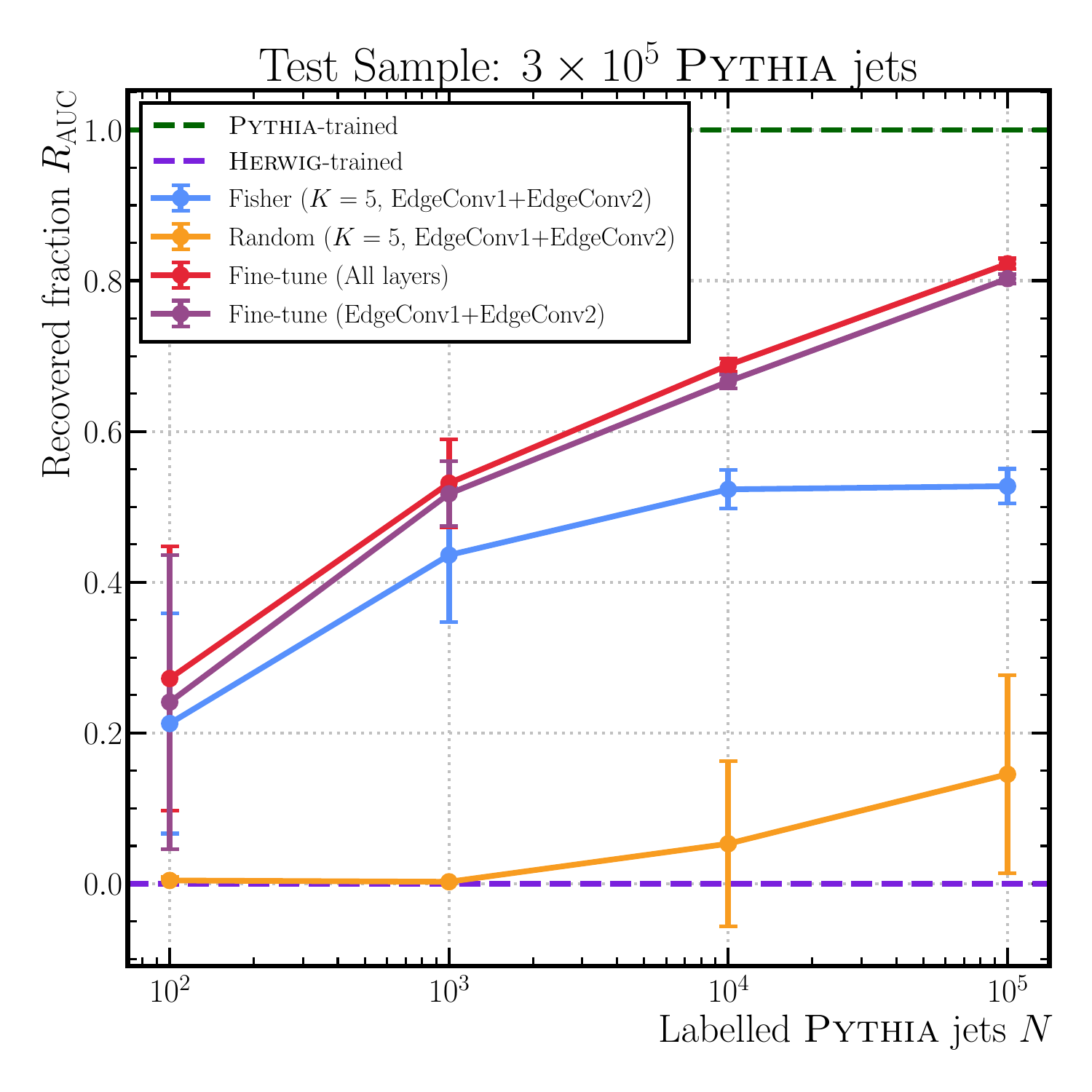}\hfill
    \includegraphics[width=0.32\textwidth]{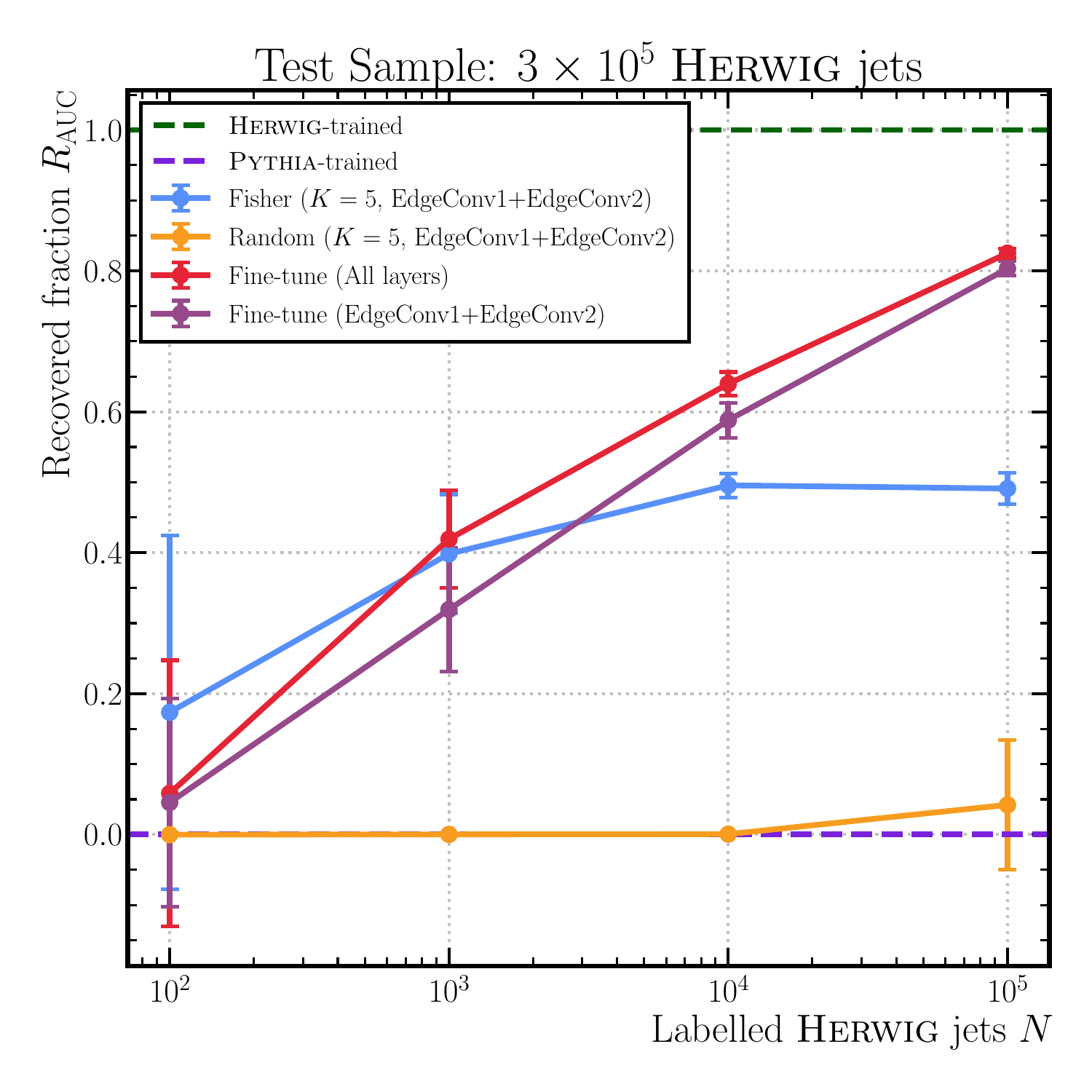}
    \caption{Recovered fraction $R_{\mathrm{AUC}}$ on the target test set against the number of labelled target jets $N$, for Fisher steering and random directions with $K = 30$ (CNN) and $K = 5$ (\texttt{ParticleNet}), and for the finetunes of the active layers and of all layers. Left: CNN, \herwig$\to$\pythia; middle: \texttt{ParticleNet}, \herwig$\to$\pythia; right: \texttt{ParticleNet}, \pythia$\to$\herwig.}
    \label{fig:R_vs_N}
\end{figure*}

Figure~\ref{fig:R_vs_K} shows the recovered fraction $R_{\mathrm{AUC}}$ as a function of the number of steering directions $K$, fit using $N = 10^4$ jets, compared to using random directions and the two finetuning strategies. Figure~\ref{fig:R_vs_N} shows how the same quantity scales with the number of labelled target jets $N$ at a fixed value $K=30$ for the CNN (left) and $K=5$ for \texttt{ParticleNet} (centre and right).

At an approximately matched parameter count, \texttt{ParticleNet} outperforms the CNN on both generators (figure~\ref{fig:network_roc}). The recovery results show that, in addition to the clear differences in architecture, the two must also differ in how their generator dependence sits in weight space. For the CNN, the attained performance recovery is observed to be weaker than for \texttt{ParticleNet} across strategies, as can be seen in figure~\ref{fig:R_vs_N} (left).

The two architectures differ most in the number of directions required to show clear improvement in performance. For the CNN,  steering along random directions leads to negligible recovery across different settings, up to the 45 directions we used in this study. Fisher steering, in contrast, matches the active-layer and fully finetuned models within uncertainties with about 10 directions, reaching a plateau at about $K=30$ (figure~\ref{fig:R_vs_K}, left). For \texttt{ParticleNet}, Fisher steering with approximately 5 directions helps the model attain performance competitive with the finetuned models. These results show that this particular architecture can be steered along very few Fisher directions, for both sides of the generator gap ($H\rightleftharpoons P$), to recover performance comparable to a finetune of tens of thousands of network parameters.

Earlier work demonstrated that a network can reach most of its performance when trained or finetuned within a random low-dimensional subspace of its parameters. This has been used to define an intrinsic dimension of the task~\cite{Li:2018intrinsic,Aghajanyan:2020intrinsic}. The behaviour of \texttt{ParticleNet} hints at the same, namely that steering along random directions in its active layers can in principle bridge the performance gap to some extent. The caveat remains however, that one needs many more directions for this. The randomly steered networks approach at most a performance level about $80\%$ ($H\to P$) of the Fisher-steered networks only when all available directions are used at $N=10^4$, though they clearly remain below it still. The Fisher steering procedure therefore identifies the low-dimensional subspace directly, as compared to a random basis which is able to reach it only by spanning it with several directions. As can also be seen, the $K=45$ random directions are not sufficient for the CNN to be steered with the same degree of success as \texttt{ParticleNet}, indicating that the intrinsic dimension for this generator dependence is different for different architectures. 

Figure \ref{fig:network_roc} shows that the generator gap is more pronounced at higher quark jet efficiencies. We therefore examine the recovery of the gluon rejection factor defined earlier, at the working point $\epsilon_Q=0.7$, corresponding to a quark jet efficiency of $70\%$. These results are summarised in tables~\ref{tab:g70_HP} and \ref{tab:g70_PH} for \texttt{ParticleNet}, and in table~\ref{tab:g70_CNN} for the CNN. We observe that at $N = 10^4$, Fisher steering along 5 directions recovers about $50\%$ of the gap in the gluon rejection factor for \texttt{ParticleNet} in the direction \pythia$\to$\herwig, and $39\%$ for \herwig$\to$\pythia. This forms a large fraction, about $77\%$ and $71\%$ respectively of what is recovered by finetuning all $152{,}668$ weights of the network. The random control, at this working point and number of directions, is unable to improve the network above the null. 

\begin{table}[t]
    \centering
    \begin{tabular}{lc}
        \toprule
        Method & $R_{1/\epsilon_G}^{(\epsilon_Q=0.7)}$ \\
        \midrule
        Fisher steering ($K=5$) & $0.39 \pm 0.01$ \\
        Random directions ($K=5$) & $0.03 \pm 0.07$ \\
        finetune, \textsc{EdgeConv1}+\textsc{EdgeConv2} & $0.53 \pm 0.02$ \\
        finetune, all layers & $0.55 \pm 0.02$ \\
        \bottomrule
    \end{tabular}
    \caption{Recovered fraction $R_{1/\epsilon_G}^{(\epsilon_Q=0.7)}$ of the gluon rejection $1/\epsilon_G$ at 70\% quark efficiency, eq.~\eqref{eq:recovery}, for \texttt{ParticleNet}, \herwig$\to$\pythia, at $K = 5$ and $N = 10^4$. Mean $\pm$ standard deviation is shown over five seeds.}
    \label{tab:g70_HP}
\end{table}

\begin{table}[t]
    \centering
    \begin{tabular}{lc}
        \toprule
        Method & $R_{1/\epsilon_G}^{(\epsilon_Q=0.7)}$ \\
        \midrule
        Fisher steering ($K=5$) & $0.50 \pm 0.02$ \\
        Random directions ($K=5$) & $0.00 \pm 0.00$ \\
        finetune, \textsc{EdgeConv1}+\textsc{EdgeConv2} & $0.58 \pm 0.05$ \\
        finetune, all layers & $0.65 \pm 0.04$ \\
        \bottomrule
    \end{tabular}
    \caption{As table~\ref{tab:g70_HP}, for \texttt{ParticleNet}, \pythia$\to$\herwig.}
    \label{tab:g70_PH}
\end{table}

\begin{table}[t]
    \centering
    \begin{tabular}{lc}
        \toprule
        Method & $R_{1/\epsilon_G}^{(\epsilon_Q=0.7)}$ \\
        \midrule
        Fisher steering ($K=30$) & $0.13 \pm 0.05$ \\
        Random directions ($K=30$) & $0.00 \pm 0.01$ \\
        finetune, \textsc{Conv1}+\textsc{Conv2} & $0.00 \pm 0.21$ \\
        finetune, all layers & $0.19 \pm 0.08$ \\
        \bottomrule
    \end{tabular}
    \caption{As table~\ref{tab:g70_HP}, for the CNN, \herwig$\to$\pythia, with $K = 30$.}
    \label{tab:g70_CNN}
\end{table}

The CNN at the same working point has a smaller gap in gluon rejection. However, Fisher steering along the $30$ directions leads to more stable improvements ($0.13\pm 0.05$) as compared to the finetune of the active layers ($0.00 \pm 0.21$), and is only slightly worse than a completely finetuned network ($0.19 \pm 0.08$). At this same working point and number of directions, we observe the random baseline to lead to no improvement for the CNN.  

\begin{figure*}[t]
    \centering
    \includegraphics[width=0.32\textwidth]{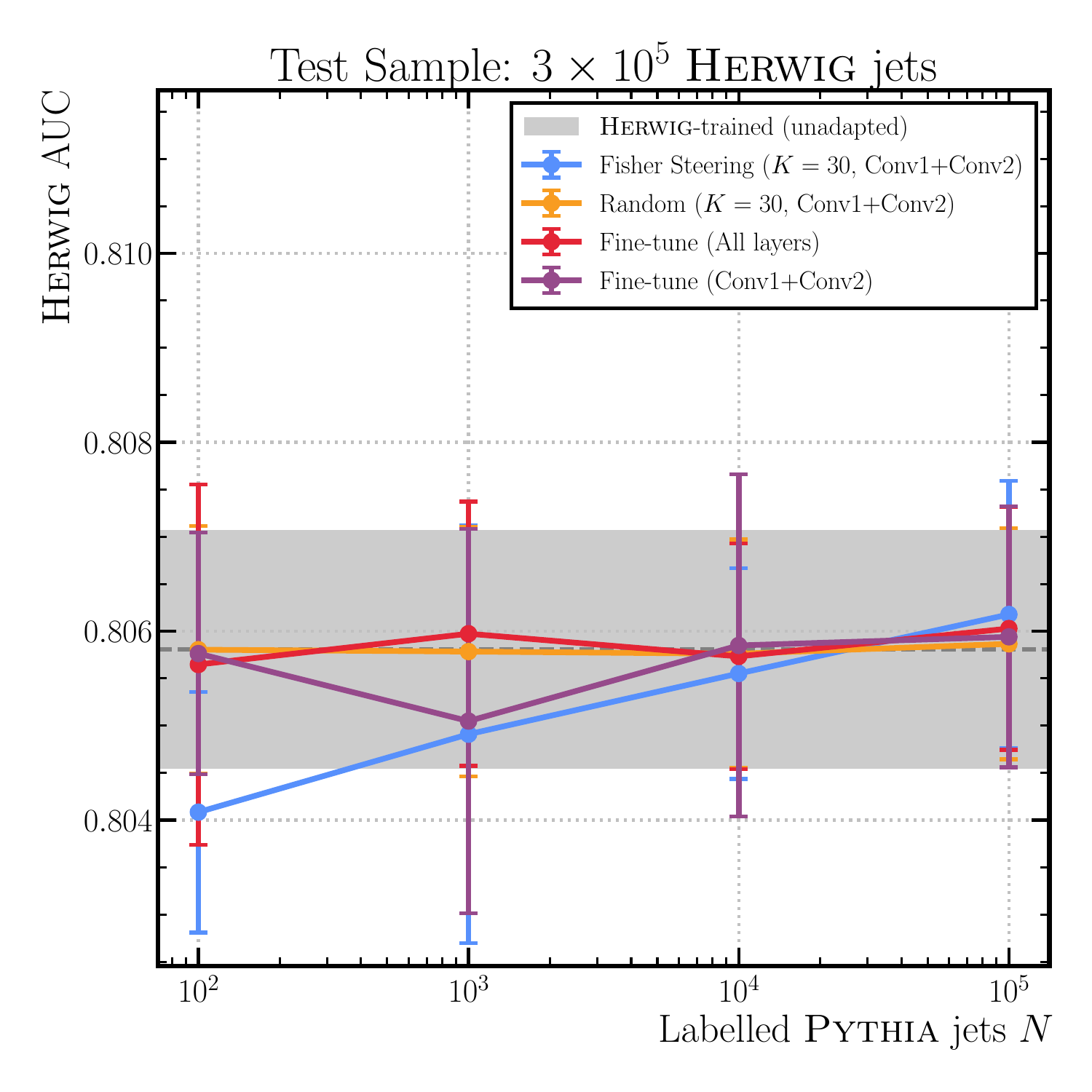}\hfill
    \includegraphics[width=0.32\textwidth]{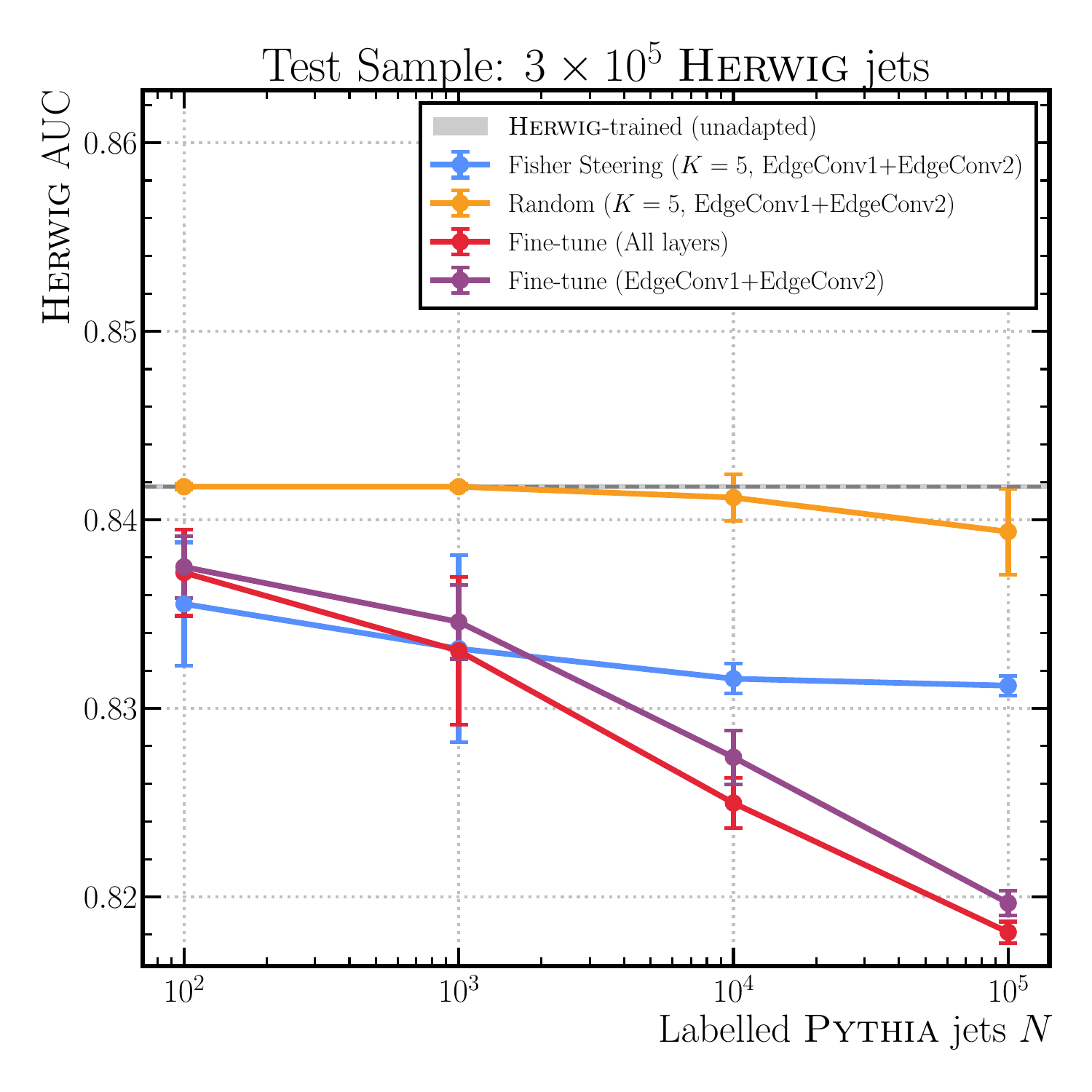}\hfill
    \includegraphics[width=0.32\textwidth]{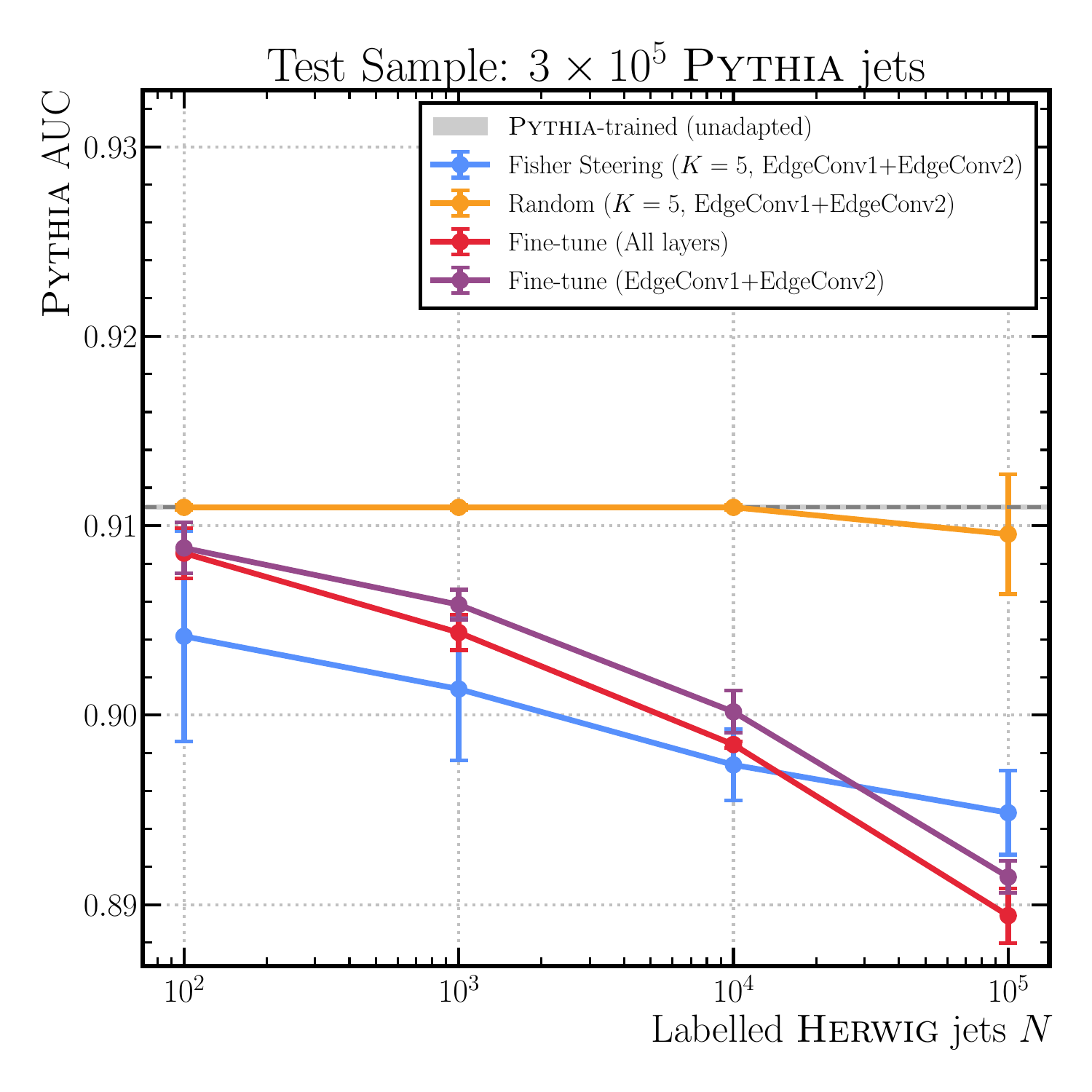}
    \caption{AUC on the $3\times10^{5}$ source-generator test jets against the number of labelled target jets $N$, for the methods and values of $K$ of figure~\ref{fig:R_vs_N}. Left: CNN, \herwig$\to$\pythia; middle: \texttt{ParticleNet}, \herwig$\to$\pythia; right: \texttt{ParticleNet}, \pythia$\to$\herwig.}
    \label{fig:source_auc}
\end{figure*}

The performance of the adapted taggers on the source generator is shown in figure~\ref{fig:source_auc}. For the CNN, the adaptation costs no measurable performance on the source. For \texttt{ParticleNet}, the gain on the target leads to a reduction in the source AUC, making this adaptation a tradeoff. In particular for the direction $H\to P$, the Fisher-steered tagger is observed to retain performance comparatively better.  At $K=5$, the random directions recover very little of the gap, and the source AUC accordingly varies negligibly compared to the base tagger.

\FloatBarrier

\section{Conclusion} \label{sec:conclusion}

We introduce a weight-space approach to adapting a trained classifier to a new domain and demonstrate it by reducing the generator dependence of quark-gluon taggers. The novelty of this \emph{weight-space repair} is the dual role of the Fisher information matrix. From a quadratic expansion around the calibrated weights, Fisher scouting estimates how much changing each layer in isolation would lower the target loss, identifying the most sensitive layers without a layer-by-layer finetune. Fisher steering then constructs the correction as a linear combination of leading Fisher eigendirections, computed in those same layers on unlabelled target samples.

For \texttt{ParticleNet}, five Fisher directions are observed to recover about half of the AUC gap in either direction between \herwig and \pythia, with the coefficients being learnt from about $10^4$ labelled target jets. This amounts to a large fraction of the gain attainable by finetuning tens of thousands of weights on the same jets. At a comparable parameter count, the CNN needs about ten directions to reach its finetuning benchmark within uncertainties, suggesting that the dimension depends on the architecture.

An experiment can fit the correction on labelled jets from a new simulation and store it alongside the nominal weights so that the original tagger can always be recovered. Comparing the two versions of the tagger on independent samples from both simulations would quantify the gain in gluon rejection on the target and the rejection retained on the source, at the quark efficiency used in the analysis. For jet tagging, a natural next test is the transfer from fast to full detector simulation.

A change of event generator is one example of a shift between the training and inference distributions of a classifier. The repair uses the response of a differentiable classifier to the target inputs, with labelled examples from the new domain to estimate the loss reduction and fit the correction. Fisher-guided weight-space repair can therefore be applied in principle well beyond particle physics.
\clearpage
\section*{Disclosure}
We acknowledge the usage of the Large Language Model (LLM) Claude Opus 5.5 for creating Python scripts to perform the mathematical calculations detailed in this paper. The scripts were manually checked by the authors, with the LLM not being responsible for any original work. Such tools have also been used for light formatting and grammatical checks on the paper text written by the authors. We take full responsibility for all output shown in this paper. 
\acknowledgments
The authors acknowledge the usage of the computing resources at the Institute for Theoretical Physics (ITP), at the Karlsruhe Institute of Technology (KIT). MK acknowledges funding from the Alexander von Humboldt Foundation. AB thanks Xunwu Zuo (EPFL Lausanne) and Roger Wolf (KIT) for insightful discussions around the problem of jet tagging, and differences across Monte Carlo generators.  

\bibliography{references}

\end{document}